\documentclass[12pt]{article}
\pdfoutput=1
\usepackage[english]{babel}
\usepackage[utf8]{inputenc}
\usepackage[T1]{fontenc}
\usepackage{amsmath}
\usepackage{amsthm}
\usepackage{amsfonts}
\usepackage{amssymb}
\usepackage{url}
\usepackage{authblk}
\usepackage{tensor}
\usepackage[bookmarks,colorlinks=true,
            citecolor=blue,linkcolor=blue,urlcolor=blue]{hyperref}
\usepackage{graphicx}
\usepackage{mathrsfs}
\usepackage{enumitem}
\usepackage{xcolor}
\usepackage{orcidlink}

\newcommand{\dd}{\mathrm{d}}

\newtheorem*{theorem*}{Theorem}
\theoremstyle{definition}

\begin{document}

\title{Standing electrovacuum spacetime: Charged test particles
       and polarized photon dynamics}
\author[1]{Syed U.\ Naqvi\,\orcidlink{0000-0002-9380-0773}}
\author[2]{K.\,S.\ Sruthy\,\orcidlink{0009-0008-3456-8485}}
\affil[1]{Institute of Nuclear Physics, Polish Academy of Sciences,
           Radzikowskiego~152, 31-342 Krak\'ow, Poland}
\affil[2]{Manipal Centre for Natural Sciences, Karnataka, India}
\date{}
\maketitle

\begin{abstract}
We study an exact standing-wave solution of the Einstein--Maxwell equations in an
expanding universe through the geodesic, geodesic-deviation and spin-optics ray
equations. The geodesic equation shows that the antinodes attract charged
particles released at rest, independently of the sign of the charge and
non-monotonically in $|q/m|$. In the deviation equation the charge adds a
field-gradient and a frame-acceleration term to the tidal tensor: on the
antinodes neutral particles are focused by the field energy, which does not
happen in vacuum, while at the extremal ratio $|q/m|=1$ the focusing cancels and
only shear remains. The spin-optics equations show that the two circular
polarizations of light are deflected in opposite directions (the gravitational
spin Hall effect); the splitting vanishes on the antinodes, peaks near the nodes,
and is modulated by the electromagnetic potential.
\end{abstract}

\section{Introduction}
\label{sec:intro}

Standing waves are a ubiquitous phenomenon throughout physics, yet in general relativity their study poses fundamental difficulties rooted in the nonlinearity of the Einstein equations. The search for a reliable, covariant criterion for the existence of gravitational standing waves was initiated independently by Stephani \cite{Stephani2003} and Chandrasekhar \cite{Chandrasekhar:1986}, who approached the problem through the concept of C-energy in cylindrically symmetric spacetimes. Their approaches differ in strictness: Stephani requires only that the gravitational energy flux vanish on time average, whereas Chandrasekhar imposed the more demanding condition that C-energy remain strictly time-independent. A covariant definition using the Burnett-Isaacson high-frequency (backreaction) limit was proposed in~\cite{Szybka:2019}, where the simplest Einstein-Rosen standing wave was identified as its prototype example.

The geodesic dynamics in these vacuum standing-wave backgrounds has since been studied in detail. Antinodes were shown to attract freely falling particles and a velocity memory effect was identified in~\cite{SzybkaNaqvi2021}. Strikingly, chaotic geodesics governed by a heteroclinic network were subsequently discovered~\cite{Szybka:2023}, with test-particle patterns reminiscent of Chladni figures and Faraday waves providing a vivid illustration of the richness hidden in exact nonlinear standing-wave solutions. A classification of the heteroclinic networks by the subharmonic Melnikov method has since shown that the dynamics is richer still, with bifurcations, including a period-doubling bifurcation, as the parameters of the solution vary~\cite{Zychowicz2026}. More recently, memory and geodesic-congruence responses have been investigated in other nontrivial gravitational backgrounds \cite{bhattacharya2026}. The relationship between the two principal families of cylindrical standing gravitational waves - the Halilsoy and Chandrasekhar solutions - has been clarified progressively: at the linearized level they correspond to two distinct types of electromagnetic polarization standing waves~\cite{Nikiel:2025}, while at the nonlinear level their backreaction effects coincide and their causal structures have been fully analyzed~\cite{Szybka:2025back}.

These results collectively show that exact gravitational standing-wave spacetimes harbor rich nonlinear physics inaccessible to perturbative approaches. Because the Einstein equations admit no superposition principle, standing gravitational waves cannot be constructed by naively combining two oppositely traveling plane waves: attempting to do so at the exact level produces singularities upon collision \cite{KhanPenrose:1971}.
Working in the cosmological (expanding) setting avoids such singularities
and provides a natural arena for nonlinear standing-wave phenomena.

The present work extends this program to the coupled
electromagnetic-gravitational sector.
A direct classical motivation comes from Grishchuk and
Sazhin~\cite{GrishchukSazhin1975}, who analyzed the weak-field generation
and detection of standing gravitational waves using electromagnetic resonators.
The quantum-nondemolition extension of this program was proposed by
Caves, Thorne, Drever et al.~\cite{RevModPhys.52.341}, who argued that
monitoring a quantum-mechanical harmonic oscillator in such a combined field
could in principle distinguish a classical from a quantum gravitational
interaction.
However, a systematic treatment of the coupled electrovacuum system at the
exact nonlinear level has remained lacking.

The notion that intrinsic angular momentum couples to spacetime curvature and
deflects a body from geodesic motion dates back to the classic work of
Mathisson and Papapetrou~\cite{Papapetrou1951,Mathisson1937}, who showed that a
spinning pole--dipole test body obeys
$\frac{D}{Ds}(mu^\alpha + u_\beta \dot{S}^{\alpha\beta})
+ \tfrac12 S^{\mu\nu}u^\sigma R^\alpha{}_{\nu\sigma\mu}=0$,
so that its orbit departs from a geodesic whenever the spin tensor
$S^{\mu\nu}$ is non-zero.
Lagrangian and pseudoclassical formulations of these equations were later
developed~\cite{Balachandran1980,Rietdijk1994}, the latter making manifest that
the spin--curvature force
$\ddot{x}^\mu \sim \tfrac12 S^{\kappa\lambda}R_{\kappa\lambda}{}^\mu{}_\nu
\dot{x}^\nu$
is the gravitational analogue of the Lorentz force, with the spin-polarization
tensor replacing the electric charge. Recent work has also examined the impact of spin-curvature coupling on worldline deviation and gravitational-wave memory in weak-wave backgrounds~\cite{acharyya2026}.
For massless fields the corresponding description is subtler: the
Mathisson--Papapetrou equations become ambiguous, and the helicity--curvature
coupling is instead captured systematically by the spin-optics (WKB) expansion
of the field equations~\cite{Oancea2020,Frolov2020,Frolov2024}, which yields the
gravitational spin Hall effect --- a helicity-dependent deflection of light and
gravitational waves~\cite{Yamamoto2018,Andersson2021}. The effect has also recently been investigated in charged Reissner-Nordström spacetime, where the background electromagnetic charge modifies the helicity-dependent ray deviation~\cite{liu2026}.

We address these questions using an exact Einstein-Maxwell solution
describing a standing electrovacuum spacetime in a cosmological setting.
The geometry is characterized through three complementary probes:
(i)~charged particle geodesics, which are attracted towards the antinodes;
(ii)~geodesic deviation for charged particle pairs in a Fermi frame, where
the interplay between the gravitational tidal tensor and the electromagnetic
field gradient produces qualitatively new effects absent in the vacuum case;
and (iii)~polarized photon propagation in the spin-optics approximation,
which reveals helicity-dependent corrections on null rays imprinted by the
standing electrovacuum geometry.
Together these three probes provide a unified exact characterization of tidal,
electromagnetic, and spin-coupling effects without invoking any weak-field
or astrophysical approximation.

The paper is organized as follows.
Section~\ref{sec:setup} presents the exact solution, its electromagnetic
potential, and the orthonormal Fermi frame at the antinodes.
Section~\ref{sec:motion} analyzes charged particle geodesics and the geodesic
deviation equation for neutral and charged particle pairs.
Section~\ref{sec:spinoptics} treats polarized photon propagation and the
gravitational spin Hall effect.
Section~\ref{sec:discussion} summarizes the results.
The appendices contain the projection of the deviation equation with its tests,
and the spin-force time profile.

\section{Exact solution and geometric setup}
\label{sec:setup}

\subsection{The standing electrovacuum metric}
\label{sec:metric}

The starting point for constructing our solution is the observation that
superposing two counter-propagating electromagnetic plane waves requires
allowing transverse gravitational degrees of freedom, because the
single-wave Alekseev metric~\cite{Alekseev:2015}
\begin{equation}\label{eq:alekseev}
  \hat{g} = \frac{1}{\sqrt{t}}\,e^{4B(t-z)}(-\dd t^2+\dd z^2)
            + t(\dd x^2+\dd y^2)
\end{equation}
(with $A^\flat=\phi(t-z)\,\dd x$, where the profile $\phi$ is free and $B$ is
fixed by $\phi$ through the Einstein--Maxwell equations; see~\cite{Alekseev:2015})
is accompanied by a gravitational domain
wall rather than a gravitational wave, as an analysis of the Kretschmann
scalar, Weyl scalars, and superenergy density reveals.
This forces us to break the homogeneity of the $\partial_x$, $\partial_y$
hypersurfaces and look for Abelian $G_2$ solutions with
hypersurface-orthogonal Killing vectors, studied in~\cite{Gowdy:1974}.

Following~\cite{Gowdy:1974} and adopting the parameterization of the vacuum
solutions of~\cite{Szybka:2019,SzybkaNaqvi2021,Szybka:2023},
we arrive at the diagonal metric
\begin{equation}\label{eq:metric}
  g = \Bigl(\frac{t}{T}\Bigr)^{-1/2} e^{f}p^{2}\,(-\dd t^2 + \dd x^2)
      + \frac{t}{T}\Bigl(p^{2}e^{-w}\,\dd y^2 + p^{-2}e^{w}\,\dd z^2\Bigr) \;,
\end{equation}
with $t>0$, $x,y,z\in[0,2\pi)$, and metric functions
\begin{equation}\label{eq:metricfunctions}
\begin{split}
  w(t,x) &= \beta\,J_0(t/\lambda)\cos(x/\lambda)\;,\\[4pt]
  p(t,x) &= 1 + e^{w(t,x)}\,\frac{t}{T}\;,\\[4pt]
  f(t,x) &= \Bigl(\frac{\beta}{2\lambda}\Bigr)^{\!2}t
             \Bigl[-2\lambda\,J_0(t/\lambda)\,J_1(t/\lambda)\cos^2(x/\lambda)
             + t\bigl(J_0(t/\lambda)^2+J_1(t/\lambda)^2\bigr)\Bigr]\;.
\end{split}
\end{equation}
Here $\beta$, $\lambda$, and $T$ are real constants and $J_k$ denotes the
Bessel function of the first kind of order $k$.
The spatial standing-wave structure is carried by the $\cos(x/\lambda)$ factor
in $w$; the time evolution is governed by $J_0(t/\lambda)$, which oscillates
with decreasing amplitude as the universe expands. The compactification of $x$
is consistent with the period $2\pi\lambda$ of $\cos(x/\lambda)$ provided
$1/\lambda\in\mathbb{Z}$, which holds for the value $\lambda=1/10$ used
throughout. For $T\to\infty$ one has $p\to1$ and the field strength vanishes;
the metric then reduces, up to a constant rescaling of the coordinates, to a
vacuum polarized Gowdy standing wave, which is our vacuum control. Its
oscillatory part coincides with that of the solution studied
in~\cite{SzybkaNaqvi2021}, whose background expansion is
different.\footnote{In~\cite{SzybkaNaqvi2021} the inhomogeneity is along $z$,
the antinodes are at $z=\lambda\pi(\tfrac12+k)$, and the transverse metric is
$t(e^{p}dx^2+e^{-p}dy^2)$ with $p=-\ln t+2\beta\sqrt\lambda\,J_0(t/\lambda)\sin(z/\lambda)$.
Here the inhomogeneity is along $x$, the antinodes are at $x=k\pi\lambda$, and
the wave function $w$ carries no $\ln t$ term. The oscillatory parts of the two
metrics coincide for $\beta=2\sqrt\lambda\,\beta_{\rm there}$, so the value
$\beta_{\rm there}=1/5$ used there corresponds to $\beta\simeq0.13$ here for
$\lambda=1/10$.}
(The limit $\beta\to0$ is instead a homogeneous electrovacuum, not a vacuum
spacetime.)

The metric~\eqref{eq:metric}--\eqref{eq:metricfunctions} satisfies the
Einstein--Maxwell equations with electromagnetic potential (in Lorenz gauge
$\nabla_\alpha A^\alpha = 0$)
\begin{equation}\label{eq:potential}
  A^\flat = \frac{1}{2}\tanh\!\Bigl[
    \ln\!\sqrt{t/T} + \tfrac{1}{2}\beta\,J_0(t/\lambda)\cos(x/\lambda)
  \Bigr]\,\dd z \;.
\end{equation}
With $G=c=1$ and the field normalized as in~\eqref{eq:potential}, the field
equations read $G_{\mu\nu}=2\bigl(F_{\mu\alpha}F_\nu{}^\alpha
-\tfrac14 g_{\mu\nu}F_{\alpha\beta}F^{\alpha\beta}\bigr)$ and
$\nabla_\mu F^{\mu\nu}=0$. We verified that~\eqref{eq:metric}--\eqref{eq:potential}
satisfy this system with \textsc{Mathematica}, and independently by computing
the Einstein tensor of a generic diagonal metric of this form and substituting
the explicit solution; the residuals are at round-off level ($\lesssim10^{-15}$).
Since $A$ has only a $z$ component and depends on $(t,x)$ alone, the Lorenz
condition holds identically.

The antinodes of the standing-wave pattern are located at
$x = k\pi\lambda$, $k\in\mathbb{Z}$, where
$w_{,x}\propto\sin(k\pi)=0$ and hence $p_{,x}=f_{,x}=0$.
The worldlines $x=k\pi\lambda$ at rest are therefore geodesics (neutral
particles stay on them), and, as we show in Section~\ref{sec:motion}, nearby
particles are on average drawn towards them.

\subsection{Orthonormal frame and Fermi transport at antinodes}
\label{sec:frame}

We introduce the orthonormal tetrad $\{e_{\hat\alpha}\}\subset TM$,
\begin{equation}\label{eq:tetrad}
\begin{aligned}
  e_{\hat{0}} &= \frac{e^{-f/2}}{p}\Bigl(\frac{t}{T}\Bigr)^{1/4}\partial_t\;,
  &\quad
  e_{\hat{1}} &= \frac{e^{-f/2}}{p}\Bigl(\frac{t}{T}\Bigr)^{1/4}\partial_x\;,\\[4pt]
  e_{\hat{2}} &= \frac{e^{w/2}}{p}\Bigl(\frac{t}{T}\Bigr)^{-1/2}\partial_y\;,
  &\quad
  e_{\hat{3}} &= e^{-w/2}\,p\Bigl(\frac{t}{T}\Bigr)^{-1/2}\partial_z\;,
\end{aligned}
\end{equation}
whose dual co-basis $\{\theta^{\hat\alpha}\}$ and the associated connection
one-forms $\omega^{\hat\alpha}{}_{\hat\beta}$ follow from Cartan's first
structure equation.
At the antinodes $x=k\pi\lambda$ the conditions $p_{,x}=f_{,x}=w_{,x}=0$
cause every component of $\omega^{\hat\alpha}{}_{\hat\beta}(e_{\hat 0})$ to
vanish, so that $\nabla_{e_{\hat 0}}e_{\hat\alpha}=0$ along the geodesics
$\gamma_k$ with four-velocity $u=e_{\hat 0}$.
Hence the tetrad is Fermi--Walker transported along $\gamma_k$ and
constitutes a local \emph{Fermi frame} at each antinode --- the frame in which
the geodesic deviation and charged-particle equations of
Section~\ref{sec:motion} take their simplest, manifestly physical form.

\section{Charged motion and geodesic deviation}
\label{sec:motion}

\subsection{Charged particle geodesics}
\label{sec:charged_geo}

For a test particle with charge-to-mass ratio $q/m$, the worldline obeys
$Du^\mu/\dd\tau = (q/m)F^\mu{}_\nu u^\nu$, with the mixed Faraday tensor
$F^\mu{}_\nu = g^{\mu\alpha}F_{\alpha\nu}$ obtained from the potential
\eqref{eq:potential}; its only non-vanishing components are $F^t{}_z$,
$F^x{}_z$, $F^z{}_t$ and $F^z{}_x$, so the electromagnetic force couples the
$(t,x)$ motion to the Killing direction $z$.
Restricting the \emph{gravitational} part to the $(t,x)$-plane
($y=y_0$ constant), the equations of motion are
\begin{equation}\label{eq:geodesic_tx}
\begin{split}
  \ddot{t}
  &+ \Bigl[(\dot{t}^2+\dot{x}^2)
       \Bigl(\frac{p_{,t}}{p}+\frac{f_{,t}}{2}-\frac{1}{4t}\Bigr)
     + \dot{x}\dot{t}\Bigl(f_{,x}+\frac{2p_{,x}}{p}\Bigr)\Bigr]\\
  &\quad{}+ e^{-f}\Bigl(\frac{t}{T}\Bigr)^{3/2}p^{-2}
     \Bigl[e^{-w}\dot{y}^2p^2\Bigl(\frac{1}{2t}+\frac{p_{,t}}{p}
           -\frac{w_{,t}}{2}\Bigr)
           +e^{w}\dot{z}^2p^{-2}\Bigl(\frac{1}{2t}-\frac{p_{,t}}{p}
           +\frac{w_{,t}}{2}\Bigr)\Bigr]\\
  &\quad{}= \frac{q}{m}\,F^{t}{}_{z}\,\dot{z}\;,\\[6pt]
  \ddot{x}
  &+ \Bigl[(\dot{t}^2+\dot{x}^2)
       \Bigl(\frac{f_{,x}}{2}+\frac{p_{,x}}{p}\Bigr)
     + \dot{x}\dot{t}\Bigl(f_{,t}+\frac{2p_{,t}}{p}-\frac{1}{2t}\Bigr)\Bigr]\\
  &\quad{}+ \frac{1}{2}\,e^{-f}\Bigl(\frac{t}{T}\Bigr)^{3/2}p^{-2}
     \Bigl(-\frac{2p_{,x}}{p}+w_{,x}\Bigr)
     \Bigl(e^{-w}\dot{y}^2p^2-e^{w}\dot{z}^2p^{-2}\Bigr)\\
  &\quad{}= \frac{q}{m}\,F^{x}{}_{z}\,\dot{z}\;,
\end{split}
\end{equation}
with overdot denoting $\dd/\dd\tau$.
The normalization $g_{\mu\nu}u^\mu u^\nu = -1$ yields the first integral
\begin{equation}\label{eq:first_integral}
  \dot{t}^2-\dot{x}^2 = e^{-f}p^{-2}\sqrt{t/T}\,
  \Bigl[1+\frac{t}{T}\bigl(p^{2}e^{-w}\dot y^{2}+p^{-2}e^{w}\dot z^{2}\bigr)\Bigr] \;,
\end{equation}
where the bracket cannot be dropped for a charged particle, which acquires
$\dot z\neq0$ (see below). The $y$ and $z$ equations are
\begin{equation}\label{eq:geodesic_yz}
\begin{split}
  \ddot{y}
  + \dot{y}\Bigl(\frac{\dot{t}}{t}
    +\bigl(\tfrac{2p_{,t}}{p}-w_{,t}\bigr)\dot{t}
    +\bigl(\tfrac{2p_{,x}}{p}-w_{,x}\bigr)\dot{x}\Bigr) &= 0\;,\\[4pt]
  \ddot{z}
  + \dot{z}\Bigl(\frac{\dot{t}}{t}
    +\bigl(w_{,t}-\tfrac{2p_{,t}}{p}\bigr)\dot{t}
    +\bigl(w_{,x}-\tfrac{2p_{,x}}{p}\bigr)\dot{x}\Bigr)
    &= \frac{q}{m}\bigl(F^{z}{}_{t}\,\dot{t}+F^{z}{}_{x}\,\dot{x}\bigr)\;.
\end{split}
\end{equation}

At the antinodes $x=k\pi\lambda$ ($k\in\mathbb{Z}$) one has
$p_{,x}=f_{,x}=w_{,x}=0$, so the transverse force on a particle at rest,
$\ddot x=-\tfrac12\bigl(f_{,x}+2p_{,x}/p\bigr)\dot t^{2}$, vanishes there. The antinodes are
\emph{not} static minima of an effective potential, however: the instantaneous
stiffness $(f+2\ln p)_{,xx}(t,k\pi\lambda)$ oscillates in sign with the phase of the
Bessel factors. For $\beta=\lambda=0.1$ and for $\beta=0.25$, $\lambda=0.1$ it
is positive during half of the interval $t\in[0.1,50]$, and its time average is
small and positive. The attraction reported below is therefore a dynamical
effect of the oscillating curvature and is established by integrating the
equations of motion, not by a static argument.

Because $\partial_z$ is a Killing vector, the charged particle possesses the
conserved canonical momentum
\begin{equation}\label{eq:pz}
  p_z = g_{zz}\,\dot z + \frac{q}{m}A_z = \mathrm{const},
\end{equation}
so a particle released at rest acquires the exact longitudinal velocity
$\dot z = (q/m)\,[A_z(t_0,x_0)-A_z(t,x)]/g_{zz}$, which is odd in $q/m$ and
vanishes for a neutral particle. This longitudinal excursion is the direct
kinematic signature of the charge. Since the metric is even in $z$ and $A$ has
only a $z$ component, the system is invariant under $(z,q)\to(-z,-q)$, which maps
the $+q$ worldline of a rest release onto the $-q$ one with $z\to-z$. This
makes the transverse coordinate $x(\tau)$ \emph{independent of the sign of
the charge} for a rest release: $x(\tau)$ is an even function of $q/m$, and
the charge first modifies the transverse motion at order $(q/m)^2$. That
correction can have either sign.

\begin{figure}[!htbp]
  \centering
  \includegraphics[width=\linewidth]{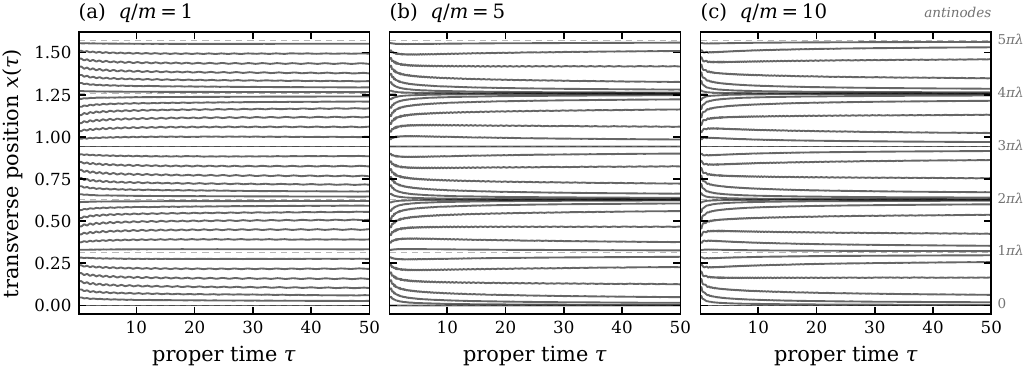}
  \caption{\textbf{Antinodal attraction of charged test particles.}
    A fan of worldlines $x(\tau)$ released at rest across $x_0\in[0,\pi/2]$,
    for (a)~$q/m=1$, (b)~$q/m=5$, (c)~$q/m=10$
    ($\beta=0.25$, $\lambda=1/10$, $T=1$, $t_0=0.1$). Dashed lines mark the
    antinodes $x=k\pi\lambda$. Exact integration of the charged geodesic
    equations. The mean fractional approach to the nearest antinode by
    $\tau=50$ is $9.4\%$, $44.9\%$, $52.9\%$ for (a)--(c), against $24.5\%$
    for neutral particles: the dependence on $q/m$ is non-monotonic and
    saturates between (b) and (c). Because $x(\tau)$ is even in $q/m$ for a
    rest release, the two signs $\pm q$ give identical panels.}
  \label{fig:fan3}
\end{figure}

Figure~\ref{fig:fan3} shows a fan of worldlines released at rest across
several antinode cells for $q/m=1,5,10$. All curves are exact solutions
of~\eqref{eq:geodesic_tx}--\eqref{eq:geodesic_yz}; no linearization is involved,
so any value of $q/m$ is admissible. The mean fractional approach to the
nearest antinode by $\tau=50$ is $\simeq24.5\%$ for neutral particles and
$\simeq9.4\%$, $44.9\%$ and $52.9\%$ for $q/m=1,5,10$. The charge dependence is
therefore not monotonic: a moderate charge weakens the attraction relative to
the neutral case, while strong coupling enhances it, and the enhancement
saturates between $q/m=5$ and $10$.
The conserved momentum~\eqref{eq:pz} and the norm $g_{\mu\nu}u^\mu u^\nu+1$
are monitored along the integration over $\tau\in[0,50]$.

\subsection{Geodesic deviation of neutral and charged particles}
\label{sec:deviation}

Consider a family of worldlines $x^\mu(\tau,s)$ with a common charge-to-mass
ratio $\eta\equiv q/m$, each parametrized by its own proper time and obeying
$Du/\dd\tau=a$, $a^\mu=\eta F^\mu{}_\nu u^\nu$. The connecting vector
$\xi=\partial_s x$ satisfies~\cite{Balakin2000}
\begin{equation}\label{eq:dev_cov}
  \frac{D^2\xi^\mu}{\dd\tau^2}
  = -R^\mu{}_{\alpha\nu\beta}u^\alpha\xi^\nu u^\beta
  + \eta\Bigl[(\nabla_\nu F^\mu{}_\alpha)\,\xi^\nu u^\alpha
  + F^\mu{}_\alpha\,\frac{D\xi^\alpha}{\dd\tau}\Bigr].
\end{equation}
Separations are measured in the comoving Fermi--Walker frame of the reference,
$e_{\hat0}=u$, $De_{\hat\imath}/\dd\tau=(a\cdot e_{\hat\imath})\,u$, which for
$\eta\neq0$ is not parallel transported. Projecting~\eqref{eq:dev_cov} on it
gives (Appendix~\ref{app:dev_derivation})
\begin{equation}\label{eq:charged_dev}
  \ddot\xi^{\hat\imath}
  = W^{\hat\imath}{}_{\hat\jmath}\,\xi^{\hat\jmath}
  + \eta\,F^{\hat\imath}{}_{\hat\jmath}\,\dot\xi^{\hat\jmath},\qquad
  W^{\hat\imath}{}_{\hat\jmath}
  = -R^{\hat\imath}{}_{\hat0\hat\jmath\hat0}
  + \eta\,\nabla_{\hat\jmath}F^{\hat\imath}{}_{\hat0}
  + a^{\hat\imath}a_{\hat\jmath},
\end{equation}
with $a^{\hat\imath}=\eta E^{\hat\imath}$, $E^{\hat\imath}=F^{\hat\imath}{}_{\hat0}$,
and dots denoting $\dd/\dd\tau$ of frame components. $W$ contains the tidal
tensor, the field-gradient term and a \emph{frame-acceleration term}
$a^{\hat\imath}a_{\hat\jmath}$. The last is not in~\eqref{eq:dev_cov}: it arises
because $\xi$ joins events of equal proper time and the rest spaces of the
accelerated observer tilt along the worldline. It vanishes for $\eta=0$,
where~\eqref{eq:charged_dev} is the standard geodesic deviation equation in the
static Fermi frame of Sec.~\ref{sec:frame}.

\paragraph{Neutral limit.}
On the antinodes the static observer measures no magnetic field and an electric
field $E^{\hat3}=-e^{-(f+w)/2}(t/T)^{-1/4}A_{z,t}$ along $e_{\hat3}$. The tidal
tensor is diagonal (Appendix~\ref{app:dev_derivation}) and its trace comes from
the Ricci tensor alone,
\begin{equation}\label{eq:tidal_trace}
  \delta^{ij}R_{\hat0\hat i\hat0\hat j}=R_{\hat0\hat0}=|E|^2>0 ,
\end{equation}
so a small ball of neutral particles is focused by the electromagnetic energy
density. In a vacuum standing wave this trace vanishes.

\paragraph{Charged case on the antinode.}
A charged particle released at rest on $x=0$ stays there and moves in $(t,z)$.
By~\eqref{eq:pz}, $g_{zz}\dot z=\eta(\Phi_0-\Phi)$ with $\Phi\equiv A_z$ and
$\Phi_0=\Phi(t_0,0)$. Its comoving frame is the static frame boosted in the
$(\hat0,\hat3)$ plane,
\begin{equation}\label{eq:boost}
\begin{gathered}
  u=\cosh\chi\,e_{\hat0}+\sinh\chi\,e_{\hat3},\qquad
  e_{\hat3'}=\sinh\chi\,e_{\hat0}+\cosh\chi\,e_{\hat3},\\
  \sinh\chi=\eta\,(\Phi_0-\Phi)\,g_{zz}^{-1/2},
\end{gathered}
\end{equation}
with $\dd t/\dd\tau=(-g_{tt})^{-1/2}\cosh\chi$. In this frame $E^{\hat3'}=E^{\hat3}$,
the magnetic field vanishes, so $F^{\hat\imath}{}_{\hat\jmath}=0$, and $W$ is
diagonal. Maxwell's equations make the field-gradient term trace-free and the
Einstein equations give $\delta^{ij}R_{\hat0'\hat i\hat0'\hat j}=|E|^2$, so
\begin{equation}\label{eq:trace_law}
  \mathrm{tr}\,W=(\eta^2-1)\,|E|^2 .
\end{equation}
A small ball of charges is focused for $|\eta|<1$ and initially expands for
$|\eta|>1$; at the extremal ratio $|\eta|=1$ the isotropic part vanishes.

The Killing vectors $\partial_y$, $\partial_z$ leave $g$ and $A$ invariant, so
translating the whole worldline gives exact solutions of~\eqref{eq:charged_dev},
$\xi^{\hat2}=g_{yy}^{1/2}$ and $\xi^{\hat3'}=g_{zz}^{1/2}\cosh\chi$, and reduction
of order gives the general transverse solution
\begin{equation}\label{eq:jacobi}
  \xi^{\hat2}=g_{yy}^{1/2}\Bigl[c_1+c_2\!\int\!\frac{\dd\tau}{g_{yy}}\Bigr],\qquad
  \xi^{\hat3'}=g_{zz}^{1/2}\cosh\chi\Bigl[c_1'+c_2'\!\int\!\frac{\dd\tau}{g_{zz}\cosh^2\chi}\Bigr],
\end{equation}
with $g_{yy}=(t/T)p^2e^{-w}$, $g_{zz}=(t/T)p^{-2}e^{w}$ along the worldline.
Across the field the charge therefore enters only through the clock
$\dd t/\dd\tau$; along it, through the factor $\cosh\chi$, and the
$\partial_z$ solution is a solution only with the frame-acceleration term.
Integrating~\eqref{eq:charged_dev} numerically from $\tau=1.2$ to $10$ reproduces
it to $5\times10^{-10}$ ($\eta=1$) and $2\times10^{-8}$ ($\eta=4$), against
$43\%$ and $56\%$ errors without that term (further tests in
Appendix~\ref{app:dev_derivation}).

\subsection{Ring of test particles}
\label{sec:ring}

Following the Tissot-diagram protocol of~\cite{SzybkaNaqvi2021}, we release a
ring of radius $r$ in the $\hat2\hat3$ plane at rest in the comoving frame,
$\xi(\tau_0)=r(0,\cos\phi,\sin\phi)$, $\dot\xi(\tau_0)=0$, around a reference
released at rest on $x=0$ at $t=\tau=0.1$. On the antinode the solution matrix
of~\eqref{eq:charged_dev} is diagonal, so the ring stays an ellipse with
semi-axes $rX^{\hat2}{}_2(\tau)$, $rX^{\hat3}{}_3(\tau)$ along $y$, $z$, independent
of $r$; a pair separated along $x$ obeys $\ddot\xi^{\hat1}=W_{11}\xi^{\hat1}$.

\begin{figure}[!htbp]
  \centering
  \includegraphics[width=\linewidth]{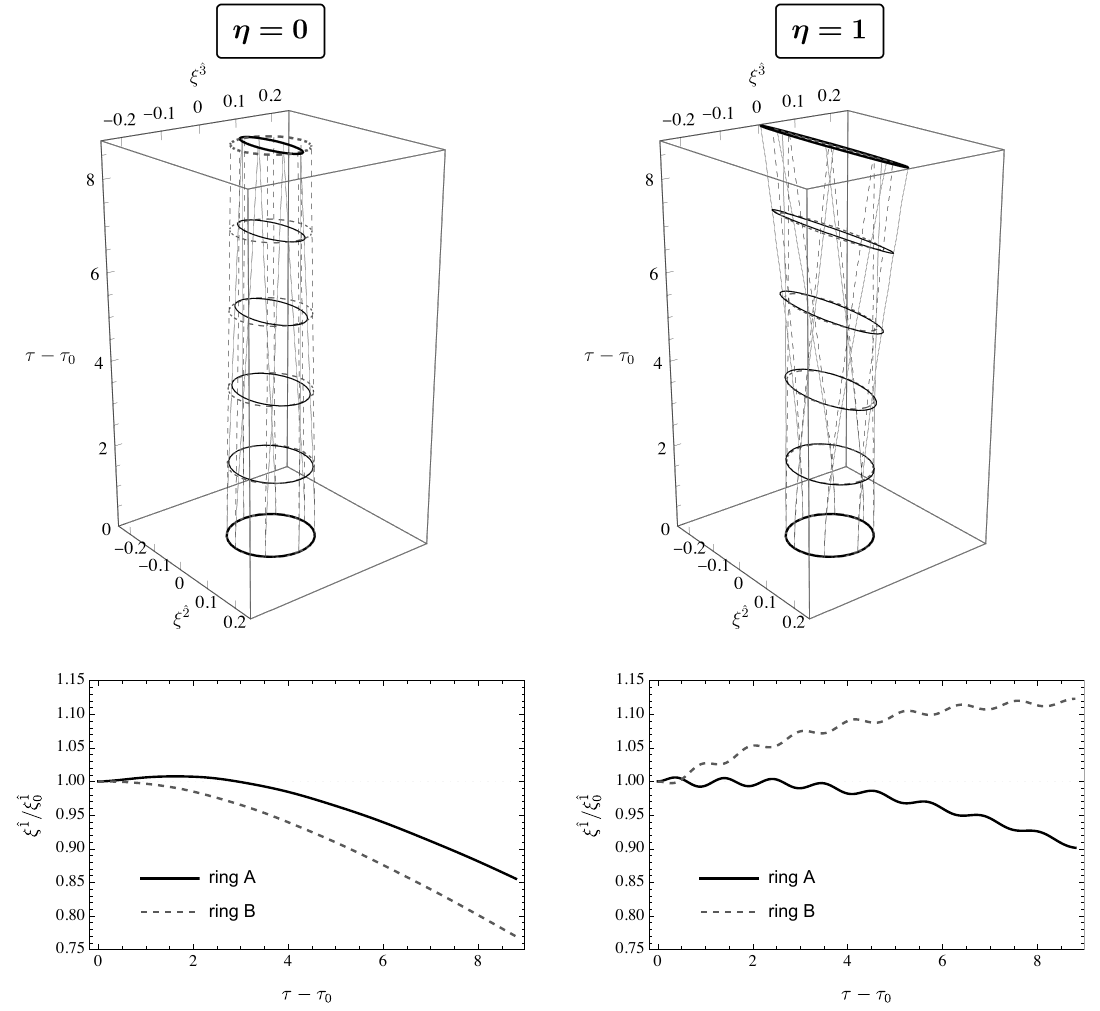}
  \caption{Rings of test particles around a reference released at rest on the
    antinode $x=0$ at $t=\tau=0.1$, in its Fermi--Walker frame; left column
    $\eta=0$, right column $\eta=q/m=1$. Top: rings of radius $r=0.1$ in the
    $\hat2$ ($y$), $\hat3$ ($z$, field direction) plane against $\tau-\tau_0$,
    same scale in both panels. Solid: ring~A ($\tau_0=1.2$); dashed: ring~B,
    released when $t$ has advanced by $\pi\lambda$; $\Delta\tau=8.8$. Bottom:
    separation along the standing-wave direction $\hat1$ ($x$).
    $\beta=\lambda=0.1$, $T=1$.}
  \label{fig:ring}
\end{figure}

Figure~\ref{fig:ring} shows ring~A, released at $\tau_0=1.2$, and ring~B,
released when $t$ has advanced by $\pi\lambda$, half a period of the standing
wave later, each followed for $\Delta\tau=8.8$.
For $\eta=0$ ring~A ends flattened along the field, with semi-axes
$(0.954,0.319)\,r$, while ring~B, released at $t\simeq T$, ends nearly round,
$(0.864,0.795)\,r$.
For $\eta=1$ both rings are stretched across the field and compressed along it,
to $(2.408,-0.099)\,r$ (A) and $(1.958,0.020)\,r$ (B): ring~A reaches a focal
point along $z$ at $\tau-\tau_0=8.11$ ($t=5.45$). The early compression is due
to the field-gradient term: at $\tau_0=1.2$, $W_{33}=-0.448$ splits into tidal
$-0.156$, field-gradient $-0.380$ and frame-acceleration $+0.088$ parts.
Equal $\tau$ is not equal $t$ (the neutral reference covers $t\in[0.71,3.92]$,
the charged one $t\in[0.76,5.80]$); at equal $t$ the neutral ring is compressed
along $z$ at least as fast, and the charged ring reaches the focal point within
the window because its proper time spans more coordinate time.
Along $x$ (bottom row of Fig.~\ref{fig:ring}), $W_{11}$ is small for $\eta=0$ and both pairs contract
smoothly. For $\eta=1$ it is about twenty times larger, dominated by the
field-gradient term, and changes sign every $\Delta t\simeq\pi\lambda$, which
produces the ripples. Ring~B starts with the opposite sign of $W_{11}$, and the
early kick leaves the A pair approaching and the B pair separating ($0.901$
against $1.123$ at the end). As in the vacuum case~\cite{SzybkaNaqvi2021}, the
final state records the phase of the standing wave at release; for charged
particles this memory is carried by the field gradient.

\section{Polarized photon propagation}
\label{sec:spinoptics}

\subsection{Spin optics and the gravitational spin Hall effect}
\label{sec:gshe_intro}

In the infinite-frequency (geometric optics) limit, photon rays follow null
geodesics and the polarization vector is parallel transported, producing the
gravitational Faraday, or Skrotskii--Rytov, rotation of the polarization
plane~\cite{Dolan2018}.
At large but finite frequency this description is incomplete: the coupling
between photon helicity and spacetime curvature generates a subleading force
that deflects the ray away from the null geodesic, with opposite sign for the
two circular polarizations.
This is the \emph{gravitational spin Hall effect}
(GSHE)~\cite{Mashhoon1974,Oancea2020,Frolov2020,HarteOancea2022}, the
gravitational counterpart of the optical spin Hall effect in inhomogeneous
media.

The effect has been analyzed mainly in stationary backgrounds, in particular
Schwarzschild~\cite{Oancea2020,Frolov2024}. In time-dependent backgrounds it has been computed for
homogeneous and isotropic Robertson--Walker cosmologies~\cite{DuvalSchucker2017},
where there is no transverse curvature gradient.
Here we compute it in an exact, nonlinear, inhomogeneous and time-dependent
electrovacuum solution, where the curvature is both spatially periodic (the
standing-wave structure in $x$) and oscillatory in time (the Bessel factor
$J_0(t/\lambda)$).
Both features leave distinct imprints on the helicity splitting.

\subsection{Spin-optics ray equations}
\label{sec:transport}

We consider a test, circularly polarized, high-frequency Maxwell field on the
background. It is a test field: its stress--energy is neglected and, being
neutral, it couples to the background only through the metric. Following the
spin-optics (subleading geometric-optics) expansion~\cite{Dolan2018,Oancea2020,Frolov2020},
the vector potential is written as
\begin{equation}\label{eq:wkb_ansatz}
  \mathcal A_\mu=\mathrm{Re}\Bigl[\bigl(a\,m_\mu+\mathcal O(\epsilon)\bigr)\,
  e^{i\mathcal S/\epsilon}\Bigr],\qquad k_\mu=\nabla_\mu\mathcal S ,
\end{equation}
where $a$ is a slowly varying amplitude, $m^\mu$ is the complex polarization
vector and $\epsilon\ll1$ is the ratio of the wavelength to the background
length scale. We normalize $k^\mu$ by the null tetrad $(k,\ell,m,\bar m)$ with
$k\cdot\ell=-1$, $m\cdot\bar m=1$ and all other products zero, built at launch
from the orthonormal frame~\eqref{eq:tetrad}:
\begin{equation}\label{eq:np_launch}
  k=\tfrac{1}{\sqrt2}\bigl(e_{\hat0}+e_{\hat3}\bigr),\quad
  \ell=\tfrac{1}{\sqrt2}\bigl(e_{\hat0}-e_{\hat3}\bigr),\quad
  m=\tfrac{1}{\sqrt2}\bigl(e_{\hat1}+i\,e_{\hat2}\bigr),
\end{equation}
so the photon initially propagates along $z$. With this normalization the
physical wave vector is $k^\mu/\epsilon$ and the frequency measured by the
static observer $e_{\hat0}$ at launch is $\omega=1/(\sqrt2\,\epsilon)$. Since
the background curvature varies on the scale $\lambda$, the effective expansion
parameter is $\epsilon/\lambda$.

To first order in $\epsilon$ the rays of the two circular polarizations obey
the spin-optics equations of Refs.~\cite{Oancea2020,HarteOancea2022} (see
also~\cite{Frolov2020}), which have the Mathisson--Papapetrou
form~\cite{Mathisson1937,Papapetrou1951} with a spin tensor fixed by the
helicity. With a reference timelike vector $t^\mu$ that is parallel
propagated along the ray, the anomalous-velocity term is $\mathcal O(\epsilon^2)$
and the system reads
\begin{align}
  \frac{\dd x^\mu}{\dd\sigma} &= k^\mu \;,
  \label{eq:ray_x}\\[4pt]
  \frac{Dk^\mu}{\dd\sigma}
  &= -\frac{1}{2}\,R^\mu{}_{\nu\alpha\beta}\,k^\nu S^{\alpha\beta}\;,
  \qquad
  S^{\alpha\beta}=\frac{s\,\epsilon}{k\cdot t}\,
  \varepsilon^{\alpha\beta\gamma\delta}k_\gamma t_\delta
  = s\,\epsilon\,\Sigma^{\alpha\beta}\;,
  \label{eq:spin_transport}
\end{align}
where $\sigma$ is the parameter along the ray, $s=\pm1$ is the helicity, and
\begin{equation}\label{eq:bivector}
  \Sigma^{\alpha\beta}=i\bigl(m^\alpha\bar m^\beta-\bar m^\alpha m^\beta\bigr)
\end{equation}
is the real unit bivector of the screen plane orthogonal to $k$ and $\ell$
($\Sigma^{\alpha\beta}\Sigma_{\alpha\beta}=2$; at launch
$\Sigma=2\,e_{\hat1}{}^{[\alpha}e_{\hat2}{}^{\beta]}$). For
$t=(k+\ell)/\sqrt2$, which equals $e_{\hat0}$ at launch, the two forms of
$S^{\alpha\beta}$ in~\eqref{eq:spin_transport} agree up to the orientation
convention for $\varepsilon^{\alpha\beta\gamma\delta}$, which only decides which
sign of $s$ is called positive helicity. We define $s$ by
$S^{\alpha\beta}=s\,\epsilon\,\Sigma^{\alpha\beta}$ with $m$ as
in~\eqref{eq:np_launch}.
Because the force is already $\mathcal O(\epsilon)$, the tetrad
$(k,\ell,m)$ entering it may be parallel transported along the ray; we do so,
which fixes $t$ as the parallel-propagated observer. At $\mathcal O(\epsilon)$
the trajectories depend on this choice through the spin supplementary
condition~\cite{HarteOancea2022}.
Numerically the force is evaluated as
$-i\,s\,\epsilon\,R^\mu{}_{\nu\alpha\beta}k^\nu m^\alpha\bar m^\beta$, which equals
\eqref{eq:spin_transport} by the antisymmetry of the Riemann tensor, and is
projected with $P^\mu{}_\alpha=\delta^\mu{}_\alpha+k^\mu\ell_\alpha+\ell^\mu k_\alpha$.
Since $k_\mu R^\mu{}_{\nu\alpha\beta}k^\nu=0$ identically, the projection only
removes a component along $k^\mu$; this changes the parametrization of the
ray, not its trajectory, and $k\cdot k=0$ is preserved.

The analogy with a massive spinning body is structural, not an identity: for
the photon $S^{\alpha\beta}$ is not an independent dynamical variable but is
fixed by $k$, the observer $t$ and the helicity, and its magnitude is
$\epsilon$, the reduced wavelength.

\subsection{Symmetries and the direction of the force}
\label{sec:reduction}

The metric is diagonal and depends only on $(t,x)$. Besides the Killing
vectors $\partial_y$, $\partial_z$ it is invariant under the reflections
$y\to-y$ and $z\to-z$, so every frame component of the Riemann tensor with an
odd number of $\hat2$ indices, or of $\hat3$ indices, vanishes (the two are
counted separately, e.g.\ $R_{\hat0\hat2\hat1\hat3}=0$). Three consequences
follow directly from Eqs.~\eqref{eq:ray_x}--\eqref{eq:spin_transport}.

\emph{(i) Exact helicity antisymmetry.} The reflection $y\to-y$ maps
$e_{\hat2}\to-e_{\hat2}$, hence $\Sigma\to-\Sigma$, which is the same as
$s\to-s$. For rays launched with $y=0$ and $k^{\hat2}=0$ it follows that
$y_{-s}(\sigma)=-y_{s}(\sigma)$ at every $\sigma$.

\emph{(ii) The force points along $e_{\hat2}$.} At zeroth order the ray stays
in the plane $y=0$, and $k$, $\ell$ remain in the span of
$e_{\hat0},e_{\hat1},e_{\hat3}$. The screen is then spanned by $e_{\hat2}$ and
a vector $n$ in that span, $\Sigma=2\,n^{[\alpha}e_{\hat2}{}^{\beta]}$, and the
counting rule leaves only the $\hat2$ component of~\eqref{eq:spin_transport}.
At launch, $n=e_{\hat1}$ and $k$ is given by~\eqref{eq:np_launch}, so a
single curvature component drives the splitting:
\begin{equation}\label{eq:force_components}
  \frac{Dk^{\hat 2}}{\dd\sigma}\bigg|_{\sigma=0}
  = \frac{\epsilon\,s}{\sqrt2}\,R_{\hat 0\hat 2\hat 1\hat 2}\;,
  \qquad
  \frac{Dk^{\hat 0}}{\dd\sigma}=\frac{Dk^{\hat 1}}{\dd\sigma}
  =\frac{Dk^{\hat 3}}{\dd\sigma}=0 .
\end{equation}
Off the antinode the ray bends in $x$ already at zeroth order,
$\dd k_x/\dd\sigma|_{\sigma=0}=\tfrac14\bigl(w_{,x}-f_{,x}-4p_{,x}/p\bigr)$, so
along the ray other components ($R_{\hat2\hat0\hat2\hat0}$,
$R_{\hat2\hat1\hat2\hat1}$, $R_{\hat2\hat3\hat2\hat3}$) also contribute to the
same $\hat2$ force. The force is therefore transverse both to the propagation
direction and to the direction of inhomogeneity $x$.

\emph{(iii) No splitting on the antinode.} On an antinode $x=n\pi\lambda$ the
metric is also symmetric under $x\to2n\pi\lambda-x$, and
$w_{,x}=p_{,x}=f_{,x}=0$. A ray launched there along $z$ stays on the antinode,
and the reflection maps $e_{\hat1}\to-e_{\hat1}$, i.e.\ $s\to-s$ with $y$
unchanged. Together with (i) this gives $y_s(\sigma)\equiv0$; consistently,
$R_{\hat0\hat2\hat1\hat2}$, built from $x$-derivatives of the metric functions,
vanishes there. The splitting is a property of the curvature gradient, not of
the wave amplitude, and the antinode ray is the built-in null control.

\subsection{Numerical results}
\label{sec:spin_numerics}

We integrate Eqs.~\eqref{eq:ray_x}--\eqref{eq:spin_transport} together with the
parallel transport of $(\ell^\mu,m^\mu)$, so that the force is always evaluated
on the transported tetrad. Evaluating it instead on the static
tetrad~\eqref{eq:np_launch} at each point is not a consistent approximation:
because the ray bends in $x$ at zeroth order, the static $k$ differs from the
true one by an $\mathcal O(1)$ amount, the force then differs at
$\mathcal O(\epsilon)$, and $\Delta y$ comes out $32\%$ too large.
The background parameters are $\beta=0.1$, $\lambda=1/10$, $T=1$, and
$\epsilon=10^{-3}$ ($\epsilon/\lambda=10^{-2}$). Rays are launched at $t_0=1$
from $x_0\in\{0.025,\,0.05,\,0.10\}$ with the tetrad~\eqref{eq:np_launch} and
integrated to $\sigma=10$ (for $x_0=0.10$ this corresponds to $t\simeq3.8$).
The two helicities share the same initial data and differ only in the sign of
$s$. The equations are solved with \textsc{Mathematica}'s \texttt{NDSolve}
(\texttt{StiffnessSwitching}, machine precision, accuracy and precision goals
$8$). We define the splitting as $\Delta y\equiv y_{s=+1}-y_{s=-1}=2y_{s=+1}$.

An independent Python integration of the same system (DOP853 with relative and
absolute tolerances $10^{-11}$ and $10^{-13}$, coordinate time as the
independent variable) keeps $|k\cdot k|$, $|k\cdot\ell+1|$ and $|m\cdot\bar m-1|$
below $3\times10^{-11}$ along the ray and conserves the generalized Killing
momentum associated with $\partial_y$~\cite{HarteOancea2022} to
$10^{-14}$. For $x_0=0.10$ it gives $\Delta y=3.40\times10^{-6}$ at
$t=3.8$, within $3\%$ of the \texttt{NDSolve} value below. Repeating it for
$\epsilon=10^{-3},10^{-4},10^{-5}$ leaves $\Delta y/\epsilon$ unchanged to seven
digits, so the splitting is linear in $\epsilon$, as it must be at leading
order. A ray launched on the antinode gives $\Delta y=0$ exactly, as required
by item (iii) of Sec.~\ref{sec:reduction}. Replacing the parallel-propagated
observer by the comoving one, $t=e_{\hat0}$, changes $\Delta y$ by a factor of
up to $3.4$ at early times but by only $0.9\%$ at $t=30$: the late-time
splitting is insensitive to the choice of observer.

\begin{figure}[!htbp]
  \centering
  \includegraphics[width=\linewidth]{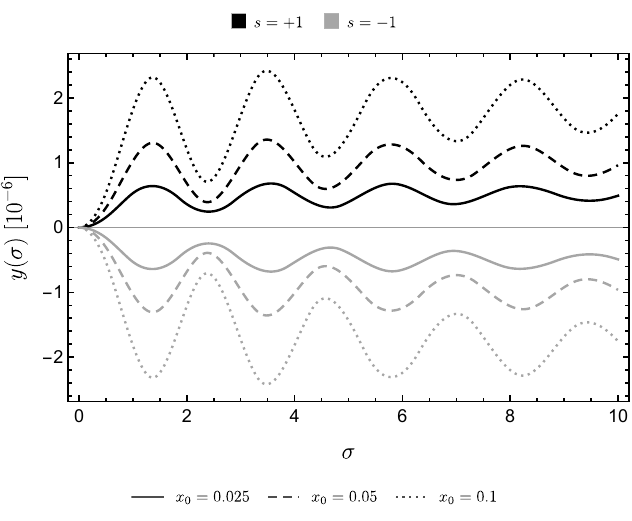}
  \caption{\textbf{Helicity-resolved transverse displacement for three launch
    positions.}
    Coordinate displacement $y(\sigma)$ for rays launched at $t_0=1$ along $z$ from
    $x_0=0.025,\,0.05,\,0.10$ ($x_0/\lambda=0.25,\,0.5,\,1$). Line style
    distinguishes $x_0$ (legend below: solid, dashed, dotted); color
    distinguishes helicity (legend above: $s=+1$ black, $s=-1$ light grey).
    Parameters: $\beta=0.1$, $\lambda=1/10$, $T=1$, $\epsilon=10^{-3}$.
    The two helicities are exact mirror images, $y_{s=-1}=-y_{s=+1}$.
    At $\sigma=10$ the splitting is
    $\Delta y=0.98,\ 1.92,\ 3.51\times10^{-6}$ for the three launch positions.
    For a ray on the antinode, $x_0=0$, the splitting vanishes identically.
    The spin force along the $x_0=0.10$ ray is shown in
    Appendix~\ref{app:spin_force}.}
  \label{fig:gshe_x0}
\end{figure}

Figure~\ref{fig:gshe_x0} shows the result. The two helicities move in
opposite directions along $y$, transverse both to the propagation direction
and to the direction of inhomogeneity. Each displacement oscillates with a
decaying amplitude about a slowly growing mean. The oscillation follows the sign changes of the spin force
(Appendix~\ref{app:spin_force}); since the force does not average to zero, the
displacement does not return to zero, and the helicities remain separated.
In coordinate terms the mean freezes at late times: the transverse coordinate velocity is suppressed by
$g^{yy}=e^{w}p^{-2}(t/T)^{-1}\propto t^{-3}$, and the independent run gives
$\Delta y=3.88\times10^{-6}$ at $t=30$ for $x_0=0.10$, $14\%$ above its value
at $t=3.8$. The proper separation $\sqrt{g_{yy}}\,\Delta y$ keeps growing with
the expansion.

The splitting depends on where the ray is launched. At $\sigma=10$,
$\Delta y=0.98$, $1.92$ and $3.51\times10^{-6}$ for $x_0=0.025$, $0.05$ and
$0.10$. The ratios, $1.96$ and $1.82$, are close to those of
$\sin(x_0/\lambda)$, $1.94$ and $1.76$, which is the $x$-profile of the
transverse gradient $w_{,x}$. An $x_0$ scan with the independent integrator
confirms this picture over a full period: $\Delta y$ vanishes on the antinodes
$x_0=0$ and $x_0=\pi\lambda$ and is largest near the node $x_0=\pi\lambda/2$,
where the gradient of the wave profile is largest. The gravitational spin Hall
effect in this spacetime is thus set by the gradient of the standing wave, not
by its amplitude.

The size of the splitting, $\Delta y/\epsilon\approx3.5\times10^{-3}$ for
$x_0=0.10$, is small even for an $\mathcal O(\epsilon)$ effect, and this is a
consequence of the launch time. The transverse gradient that the photon
samples enters through $\partial_x\ln g_{yy}=2\Phi\,w_{,x}$, with
$\Phi=\tfrac12-1/p$ the potential~\eqref{eq:potential}, and $t_0=1$ lies
close to the zero of $\Phi$ ($p=2$, $\Phi(t_0,x_0)\approx-3\times10^{-3}$).
Launching at $t_0=0.5$ or $t_0=2$ instead, the independent integrator gives
$|\Delta y|/\epsilon\approx6\times10^{-2}$ and $2\times10^{-2}$ after
$\Delta t=9$, against $3.7\times10^{-3}$ for $t_0=1$, i.e.\ six to seventeen
times larger. Since the ratio $g_{yy}/g_{xx}=(t/T)^{3/2}e^{-w-f}$, which multiplies this
gradient, does not depend on $p$ and is the same as in the vacuum Gowdy wave,
the transverse source
in the electrovacuum is exactly $-2\Phi$ times its vacuum counterpart: the
electromagnetic potential modulates the strength of the gravitational spin Hall
effect in this spacetime.

\section{Discussion and conclusions}
\label{sec:discussion}

We have characterized an exact standing electrovacuum spacetime through three
complementary test probes. Test particles are drawn towards the antinodes,
although the antinodes are not static minima of any effective potential: the
attraction is a dynamical effect of the oscillating curvature. Its strength
depends on $q/m$ non-monotonically (weaker than neutral at $q/m=1$, stronger at
$q/m=5,10$, saturating between them), and the charge sign enters only the
longitudinal excursion along the field direction. The unified geodesic deviation equation
shows that the electromagnetic energy density gives the tidal tensor a positive
trace, $R_{\hat0\hat0}=|E|^2$ on the antinodes, carried entirely by the field
direction and absent in pure vacuum standing waves. For charged pairs the
comoving Fermi--Walker frame of the accelerated reference adds a kinematic
frame-acceleration term, and the trace of the deviation matrix obeys
$\mathrm{tr}\,W=(\eta^2-1)|E|^2$: neutral balls focus, while balls with
$|\eta|>1$ initially expand. Exact solutions from the Killing vectors show that
across the field the charge enters only through the clock of the reference,
and along it through the factor $\cosh\chi$. A ring of extremal charges
($\eta=1$) is stretched across the field and reaches a focal point along it
within the interval shown, whereas the neutral ring is flattened along the
field by an amount set by the phase of the standing wave at release.
Finally, high-frequency photons undergo a gravitational spin Hall effect. By
the reflection symmetries of the metric the spin force points along $y$,
transverse to both the propagation and the inhomogeneity directions; at launch
it is set by the single component $R_{\hat 0\hat 2\hat 1\hat 2}$. The helicity
splitting is linear in $\epsilon$, vanishes for rays on the antinodes, is
largest near the nodes where the transverse gradient of the wave profile is
largest, and leaves a permanent separation of the two helicities. Its strength
is controlled by the electromagnetic potential: the transverse source is $-2\Phi$
times its vacuum counterpart, so the splitting is suppressed near $\Phi=0$.
Together these results give a unified, exact-nonlinear picture of tidal,
electromagnetic, and spin-coupling effects in a coupled electromagnetic--%
gravitational standing wave, and identify local test-particle and photon
signatures that distinguish electrovacuum from pure vacuum standing-wave
spacetimes.

\section*{Acknowledgments}

S.U.N. gratefully acknowledges the Biblioteka Narodowa w Warszawie, Poland,
where the initial groundwork for this project was carried out, and the
Wojew\'odzka Biblioteka Publiczna w Krakowie, Poland, where the final stages of
this work were completed. K.S.S. acknowledges the support of the DST-INSPIRE
Fellowship, Govt.\ of India (Reference No: DST/INSPIRE/03/2023/003051,
INSPIRE code: IF230417).

\appendix

\section{Details of the geodesic deviation analysis}
\label{app:dev_derivation}

\paragraph{Projection.}
Equation~\eqref{eq:dev_cov} follows from $[u,\xi]=0$ and the equation of
motion with the same $\eta$ on every worldline~\cite{Balakin2000}.\footnote{In
\cite{Balakin2000} the curvature term is written $+R_{\lambda\nu\kappa}{}^{\mu}
u^\lambda u^\kappa n^\nu$ with $[\nabla_\lambda,\nabla_\nu]u^\mu
=R_{\lambda\nu\kappa}{}^{\mu}u^\kappa$; with $[\nabla_\rho,\nabla_\sigma]V^\mu=R^\mu{}_{\nu\rho\sigma}V^\nu$ this is the
first term of~\eqref{eq:dev_cov}. The
two forms differ in index placement only.}
The comoving frame of the accelerated reference obeys the Fermi--Walker law
$De_{A}/\dd\tau=(a\cdot e_A)u-(u\cdot e_A)a$, i.e.\ $Du/\dd\tau=a$ and
$De_{\hat\jmath}/\dd\tau=a_{\hat\jmath}u$, so its connection along the worldline
is $\Gamma^{\hat\jmath}{}_{\hat0\hat0}=a^{\hat\jmath}$ rather than zero~\cite[Sec.~13.6]{MTW}.
Writing $\xi=\xi^{\hat0}u+\xi^{\hat\jmath}e_{\hat\jmath}$,
\begin{equation}\label{eq:Dxi}
  \frac{D\xi}{\dd\tau}=\bigl(\dot\xi^{\hat0}+a_{\hat\jmath}\xi^{\hat\jmath}\bigr)u
  +\bigl(\dot\xi^{\hat\imath}+\xi^{\hat0}a^{\hat\imath}\bigr)e_{\hat\imath}.
\end{equation}
Because every worldline of the family is parametrized by its own proper time,
$0=\nabla_\xi(u\cdot u)=2\,u\cdot D\xi/\dd\tau$; this is the condition
$u\cdot Dn/D\tau=0$ of~\cite{Balakin2000}. Hence
$\dot\xi^{\hat0}=-a_{\hat\jmath}\xi^{\hat\jmath}$ and
$D\xi/\dd\tau=V^{\hat\imath}e_{\hat\imath}$ with
$V^{\hat\imath}=\dot\xi^{\hat\imath}+\xi^{\hat0}a^{\hat\imath}$. Differentiating
once more,
\begin{equation}\label{eq:D2xi}
  \Bigl[\frac{D^2\xi}{\dd\tau^2}\Bigr]^{\hat\imath}
  =\ddot\xi^{\hat\imath}-\bigl(a_{\hat\jmath}\xi^{\hat\jmath}\bigr)a^{\hat\imath}
  +\xi^{\hat0}\dot a^{\hat\imath}.
\end{equation}
On the right-hand side of~\eqref{eq:dev_cov} the curvature term has no
$\xi^{\hat0}$ part ($R^{\hat\imath}{}_{\hat0\hat0\hat0}=0$), while the
field-gradient and Lorentz terms contribute
$\xi^{\hat0}\bigl[\eta\,(\nabla_{\hat0}F)^{\hat\imath}{}_{\hat0}
+\eta\,F^{\hat\imath}{}_{\hat\jmath}a^{\hat\jmath}\bigr]$. Differentiating
$a^{\hat\imath}=a\cdot e_{\hat\imath}$ with the Fermi--Walker law and $a\cdot u=0$
gives
\begin{equation}\label{eq:adot}
  \dot a^{\hat\imath}
  = \eta\,(\nabla_{\hat0}F)^{\hat\imath}{}_{\hat0}
  + \eta\,F^{\hat\imath}{}_{\hat\jmath}\,a^{\hat\jmath}\;,
\end{equation}
so the $\xi^{\hat0}$ terms cancel, and moving $-(a\cdot\xi)a^{\hat\imath}$ to
the right gives Eq.~\eqref{eq:charged_dev}. The $u$-component
of~\eqref{eq:dev_cov} reduces to the identity $-a\cdot V=-a\cdot V$, so the three
spatial equations are its complete content. To linear order the spatial
components $\xi^{\hat\imath}$ are the neighbor's position in the reference's
local rest space, although $\xi$ joins equal-$\tau$ rather than simultaneous
events.

\paragraph{Flat-space check.}
In Minkowski space with a uniform field $F_{zt}=E$, a charge released at rest
has $u=\cosh(\alpha\tau)\partial_t+\sinh(\alpha\tau)\partial_z$, $\alpha=\eta E$,
and $e_{\hat3}=\sinh(\alpha\tau)\partial_t+\cosh(\alpha\tau)\partial_z$. A second
charge released at rest a distance $\Delta z$ away follows the translated
worldline, so $\xi=\Delta z\,\partial_z$ and $\xi^{\hat3}=\Delta z\cosh(\alpha\tau)$.
Here $R=0$, $\nabla F=0$ and $F^{\hat\imath}{}_{\hat\jmath}=0$, and
Eq.~\eqref{eq:charged_dev} gives $\ddot\xi^{\hat3}=\alpha^2\xi^{\hat3}$, as
required. Without the frame-acceleration term it would give a constant
separation.

\paragraph{Tidal tensor on the antinode.}
With the null tetrad $k_W=(e_{\hat0}+e_{\hat1})/\sqrt2$,
$\ell_W=(e_{\hat0}-e_{\hat1})/\sqrt2$, $m_W=(e_{\hat2}+i\,e_{\hat3})/\sqrt2$ adapted
to the inhomogeneity direction, the reflections $y\to-y$, $z\to-z$ give
$\Psi_1=\Psi_3=0$, and on the antinode $\Psi_4=\Psi_0$, both real. With
$R_{\hat0\hat0}=|E|^2$ the static-frame tidal tensor is
\begin{equation}\label{eq:riemann_weyl}
  R_{\hat0\hat1\hat0\hat1} = 2\Psi_2,\quad
  R_{\hat0\hat2\hat0\hat2} = \Psi_0-\Psi_2,\quad
  R_{\hat0\hat3\hat0\hat3} = -(\Psi_0+\Psi_2)+|E|^2,
\end{equation}
with vanishing off-diagonal entries. Without the Ricci term these are the vacuum relations of~\cite{SzybkaNaqvi2021} (where the inhomogeneity is
along $z$ and $m=(e_{\hat2}-i\,e_{\hat3})/\sqrt2$; the difference is immaterial
for real $\Psi_0=\Psi_4$). We checked~\eqref{eq:riemann_weyl} symbolically on the
explicit solution ($\beta=\lambda=0.1$, $T=1$, $t=0.37,\,1.3,\,2.7,\,5$); for
example at $t=1.3$, $\Psi_0=3.853\times10^{-2}$, $\Psi_2=5.038\times10^{-3}$ and
$|E|^2=3.560\times10^{-2}$.

\paragraph{Diagonal entries of $W$.}
The entries $W_{11},W_{22},W_{33}$ along the charged worldline follow
from~\eqref{eq:charged_dev} with the boost~\eqref{eq:boost}; we evaluate them
symbolically and do not list them. Two of them can be checked without the frame
transformation: $W_{22}=\ddot G_2/G_2$ with $G_2=g_{yy}^{1/2}$ and
$W_{33}=\ddot G_3/G_3$ with $G_3=g_{zz}^{1/2}\cosh\chi$, which is the statement
that the Killing solutions in~\eqref{eq:jacobi} solve~\eqref{eq:charged_dev}.
Both identities hold for any diagonal metric of this form (checked symbolically
with arbitrary functions of $t$ for the metric components and $\Phi$), and the
second fails without the frame-acceleration term.

\paragraph{Numerical tests.}
The worldline, its Fermi--Walker frame and the deviation equation are integrated
with an eighth-order explicit Runge--Kutta method (\texttt{PrecisionGoal}~$=12$,
\texttt{AccuracyGoal}~$=14$). Along the worldlines used in
Fig.~\ref{fig:ring} the norm $|u\cdot u+1|$, the residual of the equation of
motion and the frame orthonormality stay below $10^{-9}$; the Maxwell equations
and the Bianchi identity for $\nabla F$ hold to $10^{-14}$; the frame
projections of $F$ and $\nabla F$ agree with an independent symbolic evaluation
to $5\times10^{-10}$; and $\mathrm{tr}\,W$ obeys~\eqref{eq:trace_law} to round-off. The
$\hat2$ semi-axis of the ring agrees with the quadrature~\eqref{eq:jacobi} to
$4\times10^{-9}$, and the ring end values agree with an independent SciPy
integration to all quoted digits. The Killing test of
Sec.~\ref{sec:deviation} checks $W_{22}$ and $W_{33}$; $W_{11}$ is checked
against an exactly integrated neighbor displaced along $x$, whose
difference from the linearized solution scales as $\delta^2$ for all $\eta$ tested, so there is no
upper bound on $\eta$ beyond the requirement that the separation be small.

\section{Spin-force time profile}
\label{app:spin_force}

\begin{figure}[!htbp]
  \centering
  \includegraphics[width=0.7\linewidth]{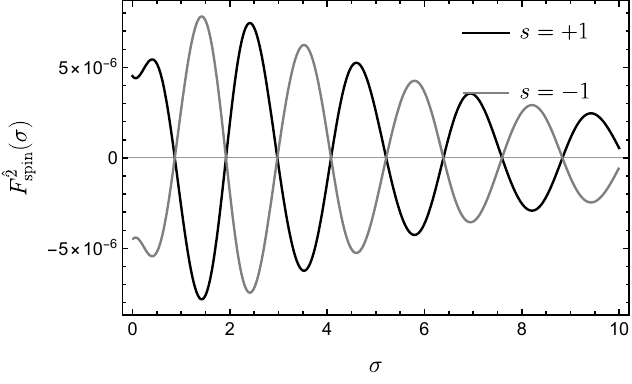}
  \caption{\textbf{Transverse spin force in the standing electrovacuum
    spacetime} (monochrome). The component
    $F^{\hat 2}_{\mathrm{spin}}(\sigma)$ of the spin-Hall force along
    $e_{\hat 2}$ for a ray launched off the antinode at $x_0=0.1$ and
    propagating along $z$; parameters as in Fig.~\ref{fig:gshe_x0}. The two
    helicities ($s=+1$ solid black, $s=-1$ dashed grey) carry equal and
    opposite forces, $F^{\hat 2}_{s=+1}=-F^{\hat 2}_{s=-1}$ pointwise. The
    force oscillates in sign and its envelope decays as the background expands;
    its accumulation along the ray yields the displacement of
    Fig.~\ref{fig:gshe_x0}.}
  \label{fig:spin_force}
\end{figure}

Figure~\ref{fig:spin_force} shows the transverse spin force
$F^{\hat 2}_{\mathrm{spin}}(\sigma)$ --- the component of $Dk^\mu/\dd\sigma$
along $e_{\hat 2}$ (Sec.~\ref{sec:reduction}) --- for a single
representative ray launched off the antinode at $x_0=0.1$, with all other
parameters as in Fig.~\ref{fig:gshe_x0}. It is the integrand whose accumulation
produces the displacement curves of the main text.

The force profile exhibits two features, each traceable to a specific element
of the geometry. (i)~\emph{Exact helicity antisymmetry:} the two helicities
carry equal and opposite forces, $F^{\hat 2}_{s=+1}=-F^{\hat 2}_{s=-1}$
pointwise, as required by the $y\to-y$ symmetry
(Sec.~\ref{sec:reduction}). (ii)~\emph{Oscillation with a decaying
envelope:} the force oscillates in sign and its amplitude decays as the
universe expands. The oscillation originates in the curvature components that
drive $F^{\hat2}$ (at launch $R_{\hat 0\hat 2\hat 1\hat 2}$ alone), whose
$x$-derivative structure carries the
Bessel factors $J_0(t/\lambda)$, $J_1(t/\lambda)$ and, through
$p_{,x}=(p-1)w_{,x}$, the potential $\Phi$. The sign changes are therefore
not at the zeros of $J_0$: on $x=0.1$, $R_{\hat 0\hat 2\hat 1\hat 2}$ vanishes at
$t=0.404,\,0.738,\,1.297,\dots$, whereas $J_0(t/\lambda)=0$ at
$t=0.240,\,0.552,\,0.865,\dots$. This
oscillatory response is specific to the time-dependent standing-wave
background; in the stationary Schwarzschild analyses~\cite{Oancea2020,Frolov2024}
the spin force along a ray varies only through the change of position along the
orbit, with no intrinsic oscillation in time. Integrated along the ray, it
produces the displacement of Fig.~\ref{fig:gshe_x0}.

\clearpage

\bibliographystyle{abbrv}
\bibliography{references}
\clearpage

\end{document}